\documentclass[draft]{agujournal2019}
\usepackage{url} 
\usepackage{lineno}
\usepackage[inline]{trackchanges} 
\usepackage{soul}
\linenumbers
\journalname{Enter journal name here}

\begin{document}
\makeatletter
\let\@oddhead\@empty
\let\@evenhead\@empty
\makeatother

\nolinenumbers
%
%


\title{Spontaneous Convective Organization in a Moist Shallow Water Model: Linear Theory and Nonlinear Simulations}

%
%




\authors{Da Yang\affil{1}}

\affiliation{1}{Department of Geophysics, Doerr School of Sustainability, Stanford University}





\correspondingauthor{Da Yang}{dayang@stanford.edu}



\begin{keypoints}
\item A moist shallow-water model simulates spontaneous convective self-aggregation from small random perturbations.
\item Aggregation develops because convectively coupled circulations import more moisture than precipitation removes.
\item The circulation scale is proportional to the geometric mean of the convective footprint and the gravity-wave travel distance.
\end{keypoints}

%
%

%
%


\begin{abstract} Cloud-resolving simulations show that convection can aggregate spontaneously over uniform sea surface temperatures, with circulations hundreds to thousands of kilometers across. We construct a moist shallow-water model of the lower troposphere to study what causes aggregation and sets its scale. Convection acts as a mass sink, depends on layer thickness and relative humidity, and has a finite footprint of about 10 km. The model simulates aggregation from random noise, with circulations of about 1,000 km. A linear analysis about radiative–convective equilibrium finds one growing mode, driven by negative gross moist stability, with peak growth near 1,000 km. The convective footprint sets the short-wave cutoff, and gravity-wave adjustment sets the long-wave cutoff. Across order-of-magnitude parameter sweeps, the circulation scale follows the fastest-growing wavelength, which scales as the geometric mean of the footprint and the gravity-wave adjustment length. This offers a minimal framework for studying convective organization.
\end{abstract}

\section*{Plain Language Summary}
Thunderstorms can cluster spontaneously even when the underlying surface is uniformly heated. These clusters are accompanied by atmospheric circulations spanning hundreds to thousands of kilometers. Why do thunderstorms cluster, and what determines the size of these circulations? We develop a simple model of the lower atmosphere to address these questions. Clustering occurs when the winds driven by thunderstorms bring in more moisture than precipitation removes, allowing moist regions to grow wetter. The size of the circulation is governed by two competing effects. Individual thunderstorms spread their influence over about 10 kilometers, suppressing the growth of small-scale variations. Over very large distances, gravity waves cannot smooth out differences in buoyancy quickly enough. Heating from thunderstorms then produces a larger local change in buoyancy and a weaker inflow of moist air, limiting the growth of large-scale circulations. Together, these effects favor circulations spanning about 1,000 kilometers, roughly 100 times the size of an individual thunderstorm. Our theory successfully predicts how this scale varies across a wide range of simulations.

%
%

\section{Introduction}
Convective self-aggregation is the spontaneous organization of initially scattered convection into persistent moist, convecting regions surrounded by dry, subsiding air. It can develop in simulations of radiative–convective equilibrium (RCE) over uniform sea surface temperature, without externally imposed horizontal variations in the forcing \cite{Held1993, Bretherton2005, Muller2022}. The resulting organization involves convection, moisture, and an overturning circulation developing together and producing coherent structures much larger and longer-lived than the individual convective events.

Feedbacks that initiate and sustain convective self-aggregation may also contribute to the development of tropical cyclones \cite{Wing2016,RamirezReyes2021} and the Madden--Julian oscillation (MJO; \citeNP{Yang2013,Yang2014,Arnold2015,Pritchard2016,Khairoutdinov2018,Yang2024}), two long-standing puzzles in tropical meteorology. In addition, mesoscale convective systems (MCSs) account for a substantial fraction of total tropical rainfall \cite{Feng2021}, yet global storm-resolving models \cite{Stevens2019} still fail to reproduce realistic MCS statistics \cite{Feng2023, Prein2026}. This deficiency underscores the need for predictive physical theories of convective organization, and self-aggregation offers a controlled setting in which to develop and test them.

Cloud-resolving model (CRM) studies have identified several processes that can promote or inhibit self-aggregation, including feedbacks involving radiation, surface fluxes, water vapor, convective heating, rain evaporation, and vapor buoyancy \cite{Tompkins2001, Bretherton2005, Wing2014, Muller2015, Tompkins2017, Yang2018a, Yang2019}. A boundary-layer framework connects these feedbacks to the energetics of the overturning circulation. For slowly evolving, large-scale circulations in a nonrotating atmosphere, gravity waves efficiently reduce horizontal buoyancy variations in the free troposphere. Appreciable buoyancy and pressure gradients can persist in the boundary layer \cite{Charney1963, Sobel2001}. Diabatic processes there can generate available potential energy by reinforcing buoyancy anomalies, for example, by heating buoyant air or cooling dense air. The conversion of this energy into kinetic energy can amplify and sustain the overturning flow \cite{Yang2018a}. A subsequent vertically resolved analysis of moist static energy highlighted the importance of the boundary layer (the lowest 2 - 3 km) during the development of aggregation \cite{Yao2022}. See \citeA{Muller2022} for a detailed review of these mechanisms. 

These findings motivate simple models focused on the boundary layer. \citeA{Yang2018b} combined momentum and thermodynamic constraints on the lower branch of a steady circulation associated with aggregation and found that its horizontal scale is set by boundary-layer depth and horizontal buoyancy contrasts. \citeA{Yang2021} subsequently developed a shallow-water model simulating the boundary layer in which triggered convective events interact with gravity waves to produce persistent aggregation. However, moisture was represented implicitly rather than through an independent prognostic equation. How does an evolving moisture field, coupled to convection and lower-tropospheric dynamics, affect the development and scale of aggregation?

Here we develop a shallow-water model with prognostic moisture. Its dry dynamics resemble those of \citeA{Gill1980, Lindzen1987, Neelin1989}. Following \citeA{Battisti1999}, we adopt a reduced-gravity interpretation of the shallow-water equations. In our model, the active layer spans the lowest 2–3 km of the troposphere and represents the lower branch of the overturning circulation. Convective precipitation depends on both relative humidity and layer thickness, with the latter serving as a measure of convective stability in the reduced system. In addition, each convective event has finite footprint to represent nonlocal effects. The model simulates the emergence of aggregation from random initial conditions and its evolution toward a statistically steady state. Linear analysis shows that aggregation arises from an instability that requires negative gross moist stability (GMS) and selects characteristic spatial scales of \(O(1{,}000\,\mathrm{km})\) over a wide range of parameters. These predictions are confirmed by nonlinear simulations. 

%


%
%
%
%
\section{A Moist Shallow Water Model}
We divide the troposphere into two layers: a lower layer of depth $D$, about 2--3 km, which we refer to as the boundary layer, and a less dense free troposphere above it. We assume that the horizontal pressure gradient vanishes in the free troposphere and that the density of the boundary layer is uniform. The density jump at the interface defines the reduced gravity $g'$ \cite{Battisti1999}. Under these assumptions, hydrostatic balance gives a horizontal pressure-gradient force of $-g'\nabla D$ throughout the boundary layer, so variations in $D$ alone set the pressure field there. For convenience, we define an equivalent depth $h$ by $gh \equiv g'D$, where $g$ is the gravitational acceleration; the pressure-gradient force is then $-g\nabla h$. Because the density is uniform, diabatic heating and cooling cannot create horizontal density gradients within the layer. Instead, they act as a mass sink and a mass source: heating converts boundary-layer air into free-tropospheric air and reduces $D$, and hence $h$, while cooling does the opposite. As density is independent of humidity, vapor buoyancy is neglected in this study \cite{Yang2020, Seidel2020, Quan2026}. 

The governing equations of our moist shallow water model are given by
\begin{equation}
	\frac{\partial u}{\partial t} + \mathbf{u} \cdot \nabla u
     - fv = - \frac{\partial}{\partial x} (g h) - \frac{u}{\tau_u}, 
	\label{eq:u} 
\end{equation}

\begin{equation}
	\frac{\partial v}{\partial t} + \mathbf{u} \cdot \nabla v + fu = - \frac{\partial}{\partial y} (g h) - \frac{v}{\tau_u},
	\label{eq:v} 
\end{equation}


\begin{equation}
	\frac{\partial h}{\partial t} + \nabla \cdot (h\mathbf{u}) = -\frac{\alpha(P)}{g}P + \frac{\alpha_r}{g}R - \frac{h - h_r}{\tau_r},
	\label{eq:h} 
\end{equation}

\begin{equation}
	\frac{\partial q}{\partial t} + \nabla \cdot (q\mathbf{u}) = C_E V (q^* - q) - P.
	\label{eq:q}
\end{equation}



\noindent Here $\mathbf{u}=(u,v)$ is the lower-tropospheric wind, and $f$ is the Coriolis parameter, which we set to zero in this study. The linear momentum damping timescale $\tau_u = 2.5$ days following \citeA{Lindzen1987}. The thickness $h$ is an equivalent depth: its mean value $h_0$ sets the gravity-wave speed $c=\sqrt{gh_0}$. The precipitation rate $P\ge0$ and the radiative cooling rate have the same units, m$^{2}$\,s$^{-3}$, which is energy per unit mass per unit time (W\,kg$^{-1}$). We use $\alpha_rR/g - (h - h_r)/\tau_r$ to represent the radiative cooling, which is a mass source to the layer. The reference value of $\tau_r = 10$ days. $R$ is constant, and there is no dependence of radiative cooling on water vapor. This is motivated by recent research showing spontaneous aggregation can occur without radiative feedbacks \cite{Yao2023, Yang2024}. The dimensionless parameter $\alpha$ is given by (Fig. 1)
\begin{equation}
	\alpha = \alpha_{\rm{min}} + (\alpha_{\rm{max}} - \alpha_{\rm{min}})S\Big(-\frac{P - P_{\alpha}}{\Delta P_{\alpha}}\Big),\qquad
    S(z)=\frac{1}{1+e^{-z}}.
	\label{eq:alpha} 
\end{equation}
$\alpha P/g$ is the rate at which convection removes thickness, so $\alpha$ is the
efficiency with which latent heating reduces $gh$. It decreases from $\alpha_{\max}$
to $\alpha_{\min}$ as $P$ rises through $P_\alpha$. $\alpha_r$ is chosen as $\alpha_{\rm{max}}$. We show later that the gross moist stability (GMS) decreases with $\alpha$. That makes the GMS depend on precipitation rate, as a more top-heavy vertical structure raises the GMS in intensifying convection, and this helps prevent runaway growth of moisture perturbations \cite<e.g.,>{Ahmed2019}. We neglect the momentum exchange with the free troposphere that accompanies the diabatic mass sources and sinks, so these do not change the wind $\mathbf{u}$ and Eqs.~(\ref{eq:u})--(\ref{eq:v}) hold as written.

\begin{figure}
    \centering
    \includegraphics[width=1.0\linewidth]{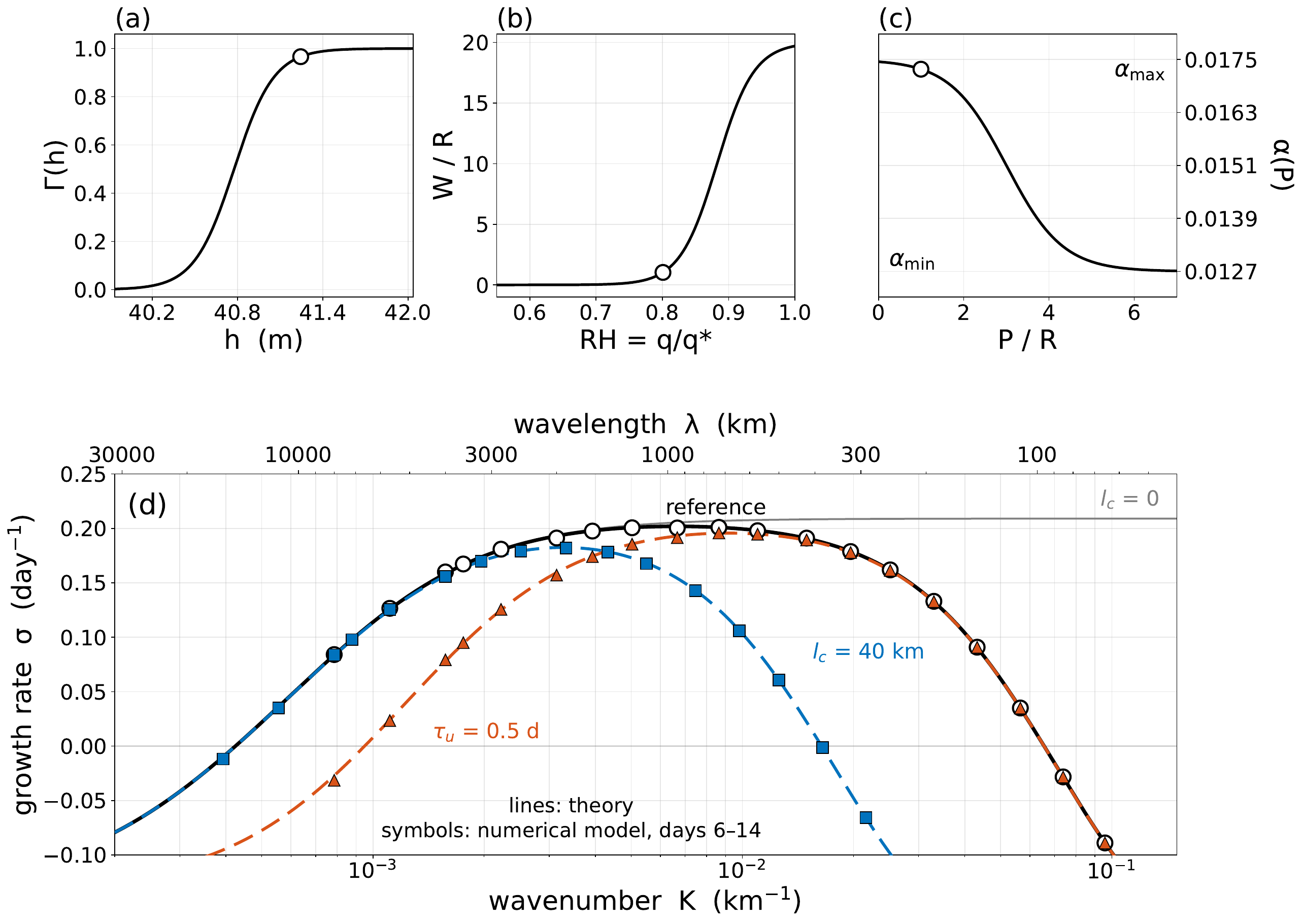}
    \caption{Convection parameterization and linear theory. Local convective precipitation is $P_{\rm loc}=\Gamma(h)\,W(\mathrm{RH})$ (Eqs.~6--7). (a) The stability function $\Gamma(h)$ increases with the layer thickness $h$: a thicker layer corresponds to a less stable stratification, which favors convection. (b) The humidity function $W$, in units of the radiative cooling rate $R$, increases with relative humidity RH. (c) The convective efficiency $\alpha(P)$, the thickness removed per unit precipitation (Eq.~5), decreases from $\alpha_{\max}$ to $\alpha_{\min}$ as $P$ increases, which increases the gross moist stability (Eq.~11). Open circles in (a)--(c) mark the radiative--convective equilibrium of the reference parameters. (d) Growth rate $\sigma$ of the unstable mode as a function of wavenumber $K$ (bottom axis) and wavelength $\lambda$ (top axis) for the reference parameters (black), $l_c$ = 40 km (blue) and $\tau_u$ = 0.5 d (orange). Lines show the linear theory (the slow root of Eq. S19 in Text S3, equivalently Eq. \ref{eq:growth-timescales}); symbols show growth rates diagnosed from the numerical model over days 6--14. The grey line is the reference case without a convective footprint ($l_c=0$), which has no short-wave cutoff.}
    \label{fig:model-formulation}
\end{figure}

The moisture variable $q$ represents the vertically integrated water vapor of the layer normalized by the constant, reference dry air mass of the layer. It is written as latent energy per unit mass of the layer (m$^2$\,s$^{-2}$). Water vapor carried upward by convection is assumed to precipitate, so that it is included in $P$, and air subsiding into the layer from above is assumed dry. We assume that relative humidity is vertically uniform within the layer and that saturation specific humidity decreases exponentially with height from its surface value $q_{\rm sat}(T_s)$, with a scale height of 3~km. Thus relative humidity $\mathrm{RH}=q/q^*$, where $q^*$ is the moisture content of a saturated layer of the reference depth $D=2.5$~km. $q^*$ is a constant as the sea surface temperature is uniform. Surface exchange coefficient $C_E\approx7.7\times10^{-7}$~m$^{-1}$ corresponds to a bulk transfer coefficient of $1.15\times10^{-3}$ acting over the layer. $V \equiv \rm max(|\mathbf{u}|, u_0)$ is the wind speed used to calculate the surface moisture flux, with a prescribed minimum $u_0 = 3$ m s$^{-1}$ that represents unresolved gustiness. Because the wind speed stays below $u_0$ in our simulations, the surface moisture flux reduces to a linear relaxation with a constant timescale, $\tau_q\equiv(C_Eu_0)^{-1}=5$~days. Text S1 gives more details of Eq. \ref{eq:q}.

We parameterize convective precipitation with a closure in the spirit of Betts--Miller-type schemes  \cite{Ahmed2021}, extended to include nonlocal effects. Deep convection requires locally unstable stratification and a humid environment, which we measure by $h$ and by the relative humidity $\mathrm{RH}=q/q^*$. The local precipitation rate implied by these conditions is
$P_{\rm loc}=\Gamma(h)\,W(\mathrm{RH})$, with
\begin{equation}
  \Gamma=S\!\left(\frac{h-h_r}{\Delta h_r}\right),
  \label{eq:Gammah}
\end{equation}
\begin{equation}
  W=\frac{W_{\max}}{1+(W_{\max}/R-1)\,e^{-(\mathrm{RH}-\mathrm{RH}_c)/\Delta\mathrm{RH}_c}},
  \label{eq:moisture closure}
\end{equation}
As $h$ increases, denser lower-layer air replaces lighter free-tropospheric air near the interface, increasing the buoyancy of a parcel of given density. This effect favors deep convection, so we make $\Gamma$ increase with $h$ (Fig. \ref{fig:model-formulation}). $W$ equals $R$ at $\mathrm{RH}_c$ = 0.8 for reference values, and increases with RH (Fig. 1). Its logarithmic growth rate is $d\ln W/d\mathrm{RH}=(1-W/W_{\max})/\Delta\mathrm{RH}_c$, so $W$ grows nearly exponentially, with e-folding scale $\Delta\mathrm{RH}_c$, where $W\ll W_{\max}$, and levels off at $W_{\max}$ in very humid columns. Because $q^*$ is fixed, the near-exponential range describes precipitation increasing exponentially with water vapor, qualitatively consistent with observations over the tropical oceans \cite{Bretherton2004}.

In addition, each convective event has a finite footprint of scale $l_c$, set by processes such as cold-pool spreading, entrainment and detrainment. Specifically, we obtain the precipitation $P$ from its local value $P_{\rm loc}$ by applying a squared modified-Helmholtz operator to $P_{\rm loc}$:
\begin{equation}
  (1-l_c^2\nabla^2)^2P=P_{\rm loc}.
  \label{eq:Helmholtz-P}
\end{equation}
In 2D, this spreads the precipitation from a point source over a finite footprint, with half falling within $2l_c$ of the source and 90\% within $4.5l_c$, so local conditions affect precipitation over a region several $l_c$ across. In the reference calculations, we set $l_c$ = 10 km, so the convective footprint is two orders of magnitude smaller than the size of aggregation. In Fourier space, Eq.~(\ref{eq:Helmholtz-P}) gives $\hat P=F_K\,\widehat{\Gamma W}$ with \[F_K=(1+l_c^2K^2)^{-2}\] where $K$ is the total wavenumber: each Fourier component of the local precipitation $\Gamma W$ is multiplied by $F_K$, which is close to one for $Kl_c\ll1$ and small for $Kl_c\gg1$. As Section 3 will show, the convective footprint suppresses growth at small scales and thereby provides the short-wave cutoff. Other representations of this nonlocal effect include parabola-shaped convective events \cite{Yang2013,Yang2014,Yang2021}, Gaussian filters \cite{Fu2024a, Fu2025}, and stochastic branching processes \cite{Ahmed2019}.

Radiative--convective equilibrium (RCE) is a statistically steady state. It provides the reference state for our numerical simulations and linear stability analysis. We consider a horizontally uniform, motionless equilibrium, with $\mathbf{u}=0$, $\partial_t h=\partial_t q=0$, and $\nabla h=\nabla q=0$. The wind speed then equals its prescribed minimum, $V=u_0$, and the Helmholtz smoothing operator leaves a uniform field unchanged, so $P_0=\Gamma_0 W_0$, where $\Gamma_0=\Gamma(h_0)$ and $W_0=W(\mathrm{RH}_0)$. Equations~(\ref{eq:h}) and (\ref{eq:q}) reduce to
\begin{equation}
-\frac{\alpha_0}{g}P_0+\frac{\alpha_r}{g}R-\frac{h_0-h_r}{\tau_r}=0,
\end{equation}
\begin{equation}
-P_0+\frac{q^*}{\tau_q}(1-\mathrm{RH}_0)=0,
\end{equation}
where $\alpha_0=\alpha(P_0)$. The first equation represents a balance between convective heating and radiative cooling, while the second expresses the balance between precipitation and surface evaporation. These equilibrium conditions together with $P_0 = \Gamma_0 W_0$ determine the three unknowns, $h_0$, $\mathrm{RH}_0$ and $P_0$ (Text S2). With parameter values in Table S1, we have $\rm RH_0 = 0.801$, $h_0 = 41.2$ m, $P_0 = 0.996 R$, $\Gamma_0 = 0.966$,  and $W_0 = 1.031 R$. The RCE moisture is $q_0 = \rm{RH} q^*$. 

We solve Eqs.~(1)--(8) numerically in a doubly periodic square domain, 8,000 km across with a 5 km grid unless stated otherwise (details in Text S4). Each simulation starts from the RCE state at rest, with Gaussian white noise added to the moisture field, and runs for 100 days. 
The parameter values are listed in Table S1.

This simple model can successfully simulate convective self-aggregation. Figure 2 shows the evolution of relative humidity and wind in a suite of simulations with different domain sizes (see also Movie S1). Convection aggregates in every domain except the smallest, 100 km $\times$ 100 km. This agrees with CRM simulations, in which convection aggregates more readily in larger domains \cite{Bretherton2005, Muller2012}. On day 15, weak moisture anomalies with scales of a few hundred kilometers have emerged from the initial noise; RH departs from its equilibrium value by only a few tenths of a percent. The wind generally points toward the moist regions, and moist and dry regions are of comparable size. By day 40, RH ranges from 0.77 to 0.85 and the pattern has become strongly asymmetric--a sign of nonlinearity: in all four aggregating simulations, the moist regions have contracted into compact patches and bands surrounded by a broad, weakly dry environment. By day 100, the patches have merged into a few long, narrow bands in the three largest domains, and the pattern evolves only slowly. Similar bands have been reported in CRM simulations (e.g., Fig. 1 of \citeNP{Muller2015}). In the 200 km $\times$ 200 km domain, the moist region is a single circular patch about 100 km across. 

What is the aggregation mechanism in the larger domains? Why does it fail in the smallest one? What sets the spatial scale of the aggregated state? We now develop a linear theory to address these questions. 

\begin{figure}
    \centering
    \includegraphics[width=1\linewidth]{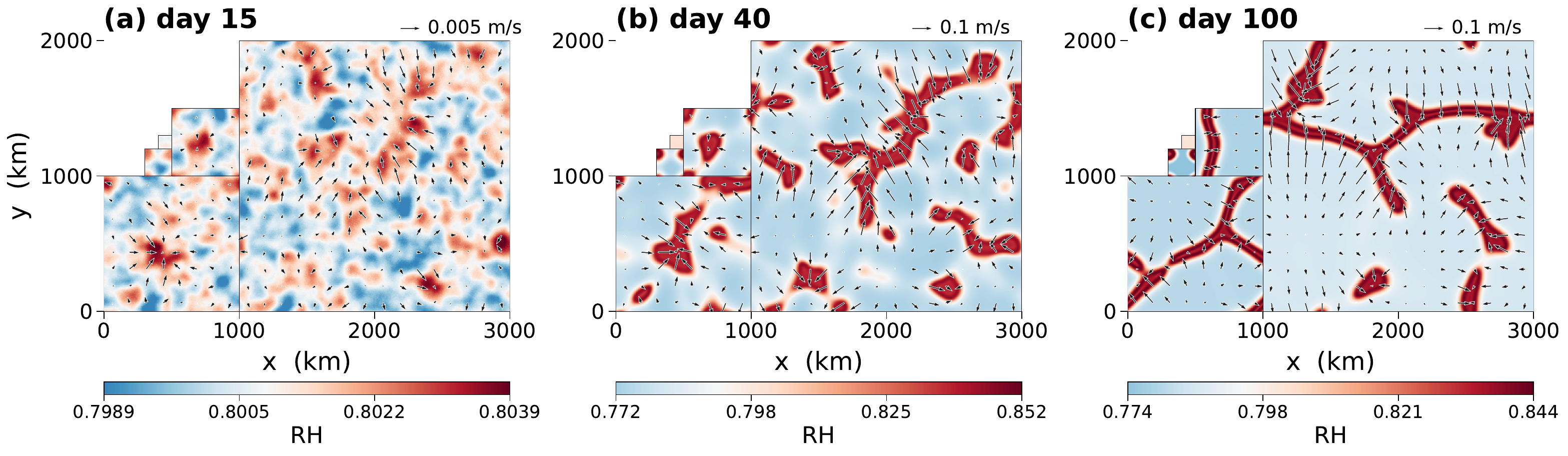}
    \caption{Development of convective self-aggregation in domains of different sizes. Relative humidity (RH, colors) and wind (arrows) on (a) day 15, during the linear growth phase, (b) day 40, shortly after the growth has saturated, and (c) day 100, as the simulations reach equilibrium. Each panel combines five independent simulations with the reference parameters in doubly periodic square domains of 2,000, 1,000, 500, 200 and 100 km, drawn at their relative sizes. Arrows show the wind averaged over 125 km $\times$ 125 km blocks, with the reference arrow above each panel; they are omitted in the two smallest domains. Moist regions develop, with the wind converging into them, in all domains of 200 km and larger. The 100 km domain, whose longest wave is comparable to the short-wave cutoff $\lambda_S$, remains nearly uniform.}
    \label{fig:maps-staggered-domain}
\end{figure}

\section{Linear Theory}
We linearize the shallow water equations about the RCE state, assume wave-like solutions proportional to exp[$\sigma t + i(kx + ly)]$ with $K^2 = k^2 + l^2$, and solve for the linear growth rate of convective self-aggregation. Two convective timescales emerge: $\tau_{CD}$, over which convection removes a moisture anomaly, and $\tau_{CH}$, over which it removes a thickness anomaly (defined in Text S3; values in Table S1). The linearized system has three roots: a damped gravity-wave pair and a slow, non-propagating mode, which is the one that grows. The detailed derivation is provided in Text S3. Here, we present the key steps and results, emphasizing the underlying physical intuition.

\subsection{Instability mechanism}
We define the effective gross moist stability,
\begin{equation}
    M \equiv c^2-\alpha_e q_0,\quad \mbox{non-dimensional version: }
\widehat M\equiv\frac{M}{c^2},
\end{equation}
which quantifies the efficiency with which the convectively coupled circulation transports moisture in this model. Here $\alpha_e\equiv d(\alpha P)/dP$ is the effective convective efficiency evaluated at RCE.

The mechanism is clearest when gravity waves keep the thickness uniform. Convergence then balances the convective mass sink, $h_0\delta'=-(\alpha_e/g)P'$, where primed variables denote perturbations about the RCE, and $\delta'\equiv\nabla\cdot\mathbf{u}'$ is the divergence. The moisture budget becomes
\begin{equation}
  \partial_t q' = -q_0\delta' - P' - \frac{q'}{\tau_q} = -\widehat{M}\,P' - \frac{q'}{\tau_q}.
  \label{eq:wtg-budget}
\end{equation}
In this fast gravity-wave limit, $h' \to 0$, so precipitation anomalies arise solely from moisture anomalies, $P'\approx F_Kq'/\tau_{CD}$, which gives 
\begin{equation}
  \sigma = -F_K\widehat{M}/\tau_{CD}-1/\tau_q.
  \label{eq:wtg-growth-rate}
\end{equation}
For instability to occur ($\sigma>0$), the convergence that accompanies precipitation must import more moisture than precipitation removes, i.e., $M<0$, as in moisture modes \cite<e.g.,>{Raymond2007,Sobel2013,Adames2016,Ahmed2019}. The growth rate decreases monotonically with wavenumber, so the longest wave grows fastest. This scale dependence comes entirely from the footprint: without it, as in many moisture-mode models, $F_K=1$ and all scales grow at the same rate. As we show next, a preferred intermediate scale emerges only when gravity-wave adjustment takes a finite time.

Allowing for finite gravity-wave adjustment adds a third term, and the linear growth rate for convective aggregation becomes (Fig. \ref{fig:model-formulation}d)
\begin{equation}
  \sigma = - \frac{F_K \widehat{M}}{\tau_{CD}}
  - \frac{1}{\tau_q}
  - \frac{1}{c^2 K^2 \, \tilde{\tau}_u \tilde{\tau}_r}
    \left[ \frac{1}{\tilde{\tau}_q}
    + F_K \left( \frac{1}{\tau_{CD}}
    + \frac{\tilde{\tau}_r}{\tau_{CH} \, \tilde{\tau}_q} \right) \right],
    \label{eq:growth-timescales}
\end{equation}
with $1/\tilde\tau_x\equiv1/\tau_x+\sigma$ for $x=u,r,q$. Equation (\ref{eq:growth-timescales}) shows that three physical processes govern the growth of convective self-aggregation. The first term is the moisture imported by the convectively coupled circulation minus that removed by precipitation; it is a net moisture source in convective regions when the GMS is negative. The second term is the linear damping of moisture anomalies by surface fluxes. The third term accounts for the finite efficiency of gravity-wave adjustment. Its nondimensional prefactor is
\[\frac{1}{c^2K^2\tilde{\tau}_u\tilde{\tau}_r} = \left(\frac{K^{-1}}{\tilde{l}_{\rm grav}}\right)^2, \]
where $\tilde{l}_{\rm grav}\equiv c\sqrt{\tilde{\tau}_u\tilde{\tau}_r}$ is the characteristic distance over which gravity waves adjust buoyancy perturbations before they are damped. The prefactor therefore compares the spatial scale of the circulation, $K^{-1}$, with this distance. When the circulation is much smaller than $\tilde{l}_{\rm grav}$, gravity-wave adjustment is efficient, buoyancy perturbations are small, and diabatic heating is approximately balanced by convergence. Under these conditions, a negative GMS gives rise to instability if circulation-induced moistening outweighs surface-flux damping. At sufficiently large scales, however, gravity-wave adjustment becomes inefficient, and the third term, which is negative and grows as $K^{-2}$, suppresses the instability. Because the footprint suppresses the smallest scales, the growth rate peaks at an intermediate scale.

Equation (\ref{eq:growth-timescales}) is implicit in $\sigma$, because the tilded timescales depend on $\sigma$. Neglecting this dependence does not change the instability mechanism, and it leaves the short-wave and long-wave cutoffs exact, because $\sigma = 0$ there. However, it does significantly shift the predicted wavelength, so we retain it. Near the peak the growth-rate curve is broad, so $\sigma$ on the right-hand side can be replaced by a constant, $\sigma_*$, which makes the equation explicit.

\subsection{Scale selection}

In the limit of short waves (large $K$), the third term can be neglected in Equation (\ref{eq:growth-timescales}). The marginally unstable wavenumber is given by setting $\sigma=0$ ($\tilde{\tau}_x = \tau_x$):
\[
\frac{F_K|\widehat M|}{\tau_{CD}}-\frac{1}{\tau_q} \simeq 0.
\]
This gives the short-wave cutoff wavenumber:
\begin{equation}
K_Sl_c\simeq
\left(\sqrt{\frac{|\widehat M|}{\varepsilon}}-1\right)^{1/2},
\qquad
\varepsilon \equiv \frac{\tau_{CD}}{\tau_q}
\label{eq:short-K}
\end{equation}
Therefore, the shortwave cutoff wavelength $\lambda_S = 2\pi/K_S \sim O(10 l_c)$. This result may suggest that the finite footprint of convection may have also played a role in scale selection in the earlier models with a finite convective footprint.

In the limit of long waves (small $K$), $F_K \simeq 1$. We keep all three terms in Equation (\ref{eq:growth-timescales}) with $\sigma = 0$ ($\tilde{\tau}_x = \tau_x$) and get 

\begin{equation}
  K_L \, l_{\mathrm{grav}} \simeq
  \left( \frac{B(\tau_q, \tau_r)}{|\widehat{M}| - \varepsilon} \right)^{1/2} ,
  \qquad
  B(\tau_q, \tau_r) \equiv 1 + \frac{\tau_{CD}}{\tau_q}
  \left( 1 + \frac{\tau_r}{\tau_{CH}} \right) ,
\label{eq:long-K}
\end{equation}
where $l_{\rm grav}\equiv c\sqrt{\tau_u\tau_r}$ $\simeq8.7\times10^3$ km for the reference parameter values is the e-folding distance of the steady response of gravity waves damped by linear drag ($\tau_u$) and thickness relaxation ($\tau_r$). This is the value of $\tilde{l}_{\rm{grav}}$ at $\sigma = 0$. 

\begin{figure}
    \centering
    \includegraphics[width=1\linewidth]{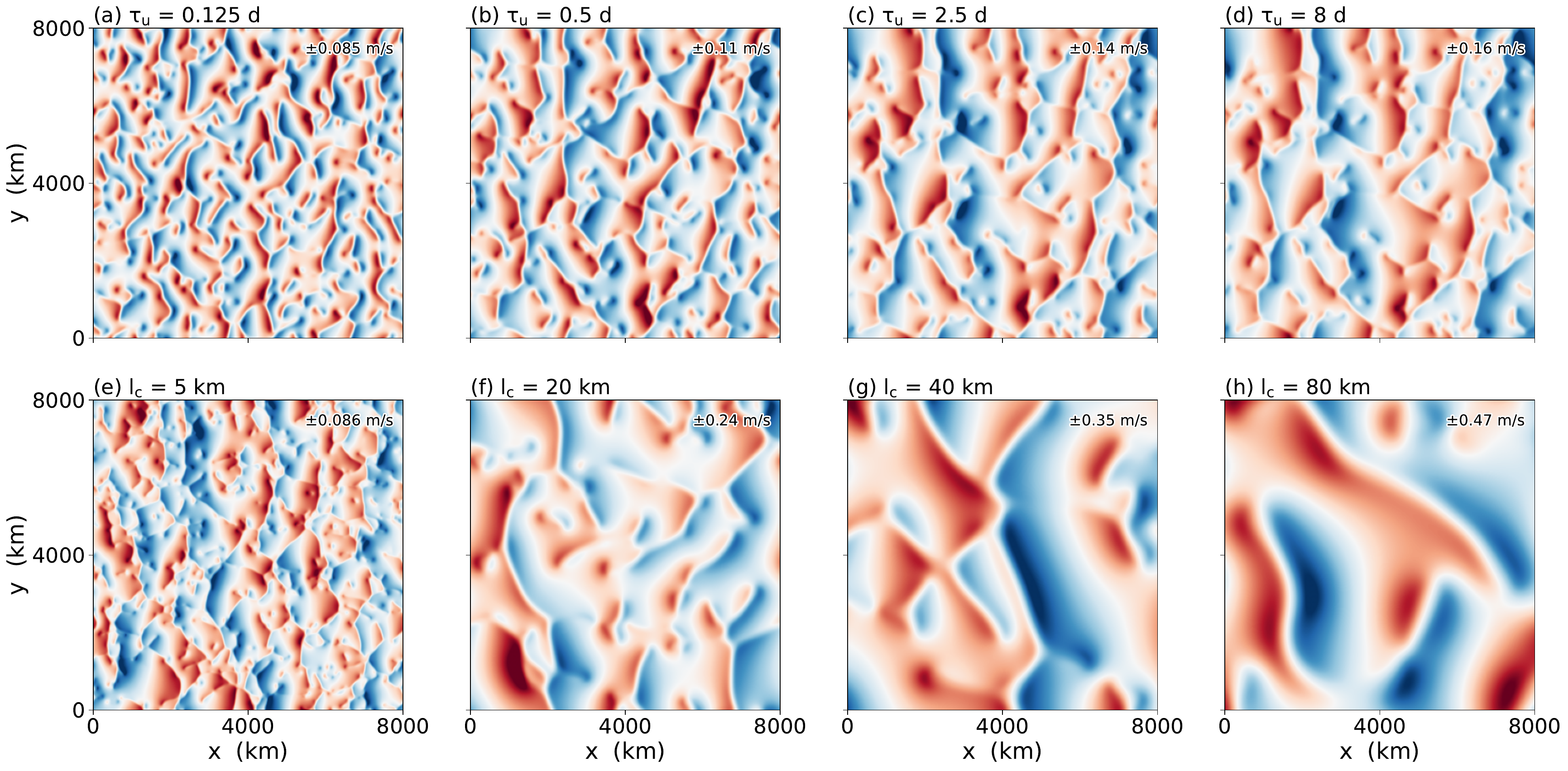}
    \caption{Circulation patterns across the parameter sweeps. Horizontal wind $u$ on day 100 in eight simulations (red positive, blue negative). (a)--(d) Drag timescale $\tau_u$ = 0.125, 0.5, 2.5 and 8 d; (c) is the reference simulation. (e)--(h) Convective footprint $l_c$ = 5, 20, 40 and 80 km; the reference value, 10 km, is panel (c). All other parameters have their reference values. The color range differs between panels and is given in the upper right corner of each. The simulations in (g) and (h) use a 16,000 km domain with a 10 km grid, of which one quarter is shown. This is because the circulation scale already approaches the standard 8000 km domain size. The others use an 8000 km domain with a 5 km grid and start from the same random moisture perturbation, so their patterns resemble one another. In (e) the footprint equals the grid spacing.}
    \label{fig:map-parameter-sweep}
\end{figure}

The growth rate near the peak varies slowly with wavenumber, so we approximate it with the growth rate with fast gravity-wave adjustment and vanishing footprint (grey line in Fig. \ref{fig:model-formulation}d) 
\begin{equation}
    \sigma_* \equiv \frac{|\widehat M|}{\tau_{CD}} - \frac{1}{\tau_q} = \frac{|\widehat M| - \varepsilon}{\tau_{CD}}.
\label{eq:sigma*}
\end{equation}
This can be derived from Equation \ref{eq:growth-timescales} by omitting the third term on the right-hand side and setting $F_K = 1$. This equation means $|\widehat{M}| = \tau_{CD}/\tilde{\tau}_q$ when $\tilde{\tau}_q$ is evaluated at $\sigma_*$. We plug these into the right-hand side of Eq. (\ref{eq:growth-timescales}), keep leading order terms and get a closed-form expression for the growth rate: 
\begin{equation}
  \begin{array}{r@{}l}
    \sigma(K)
      & \displaystyle {}\simeq \frac{|\widehat{M}|}{\tau_{CD}} - \frac{1}{\tau_q}
        - \frac{2|\widehat{M}|}{\tau_{CD}} \, (K l_c)^2
        - \frac{B(\tilde{\tau}_q, \tilde{\tau}_r)}{\tau_{CD} \, (K \tilde{l}_{\mathrm{grav}})^2},
  \end{array}
  \label{eq:growth-rate-near-peak}
\end{equation}
with $B(\tilde{\tau}_q, \tilde{\tau}_r) \displaystyle {}= 1 + |\widehat{M}| \left( 1 + \tilde{\tau}_r/\tau_{CH} \right)$.
To estimate the wavenumber of the maximum growth rate, we then set $d\sigma/dK = 0$ and get
\begin{equation}
  K_P \sqrt{\tilde{l}_{\mathrm{grav}} \, l_c}
  \simeq
  \left(
    \frac{B(\tilde{\tau_q}, \tilde{\tau_r})}
         {2 |\widehat{M}|}
  \right)^{1/4}.
  \label{eq:peak-K}
\end{equation}
We define the fastest-growing wavelength $\lambda_P = 2\pi/K_P$. Combining Eqs.~(\ref{eq:short-K}), (\ref{eq:long-K}) and (\ref{eq:peak-K}), we can further show
\begin{equation}
    \lambda_P \propto \sqrt{\tilde{l}_{\rm grav} l_c} \propto \sqrt{\lambda_S \lambda_L}.
  \label{eq:KP_geometric_mean}
\end{equation}
Thus the fastest-growing wavelength is proportional to the geometric mean of the short-wave and long-wave cutoff wavelengths ($\lambda_S$ and $\lambda_L$). More details are in Text S3. 


\begin{figure}
    \centering
    \includegraphics[width=0.5\linewidth]{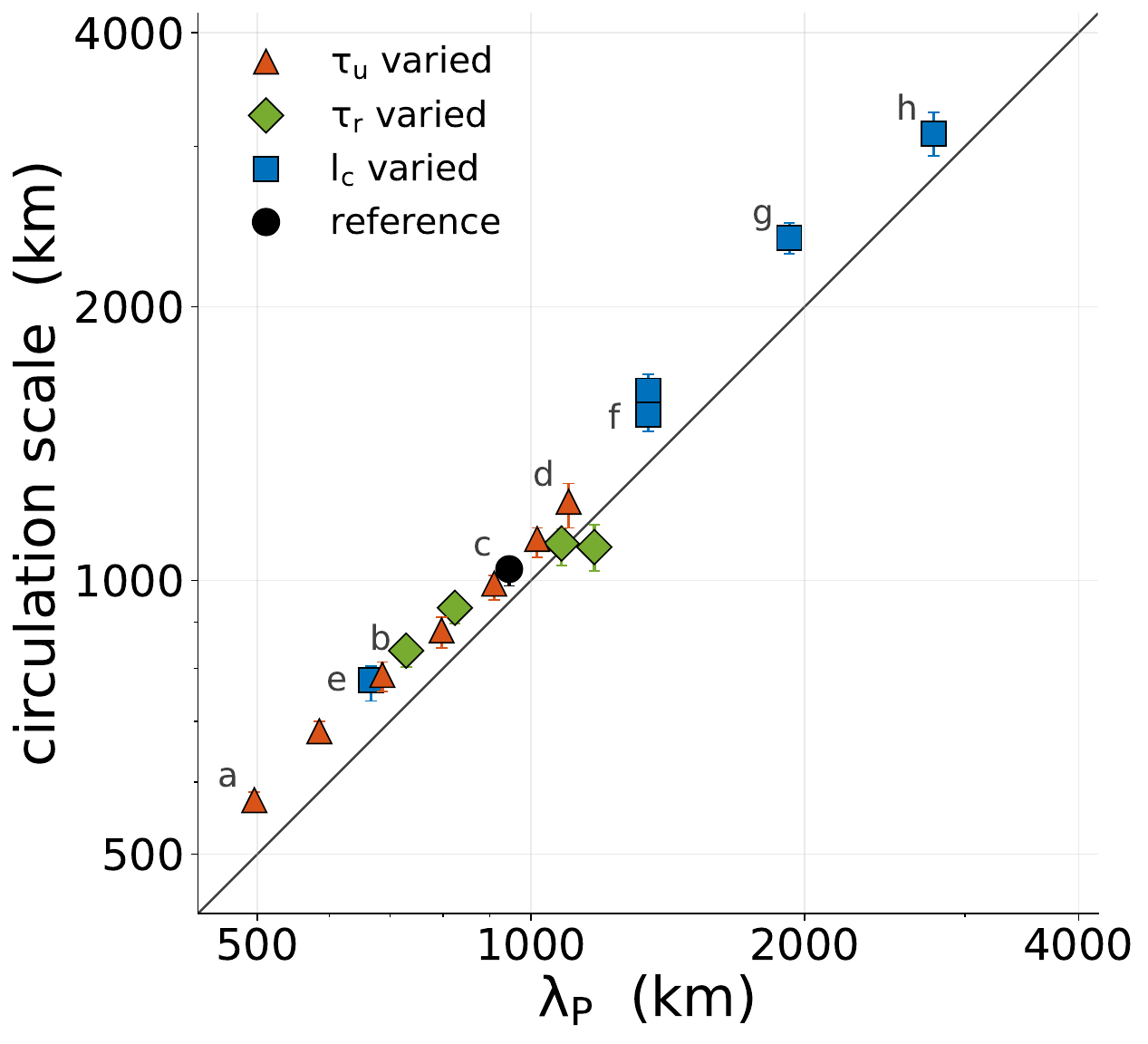}
    \caption{Circulation scale at statistical equilibrium against the fastest-growing wavelength of the linear theory, $\lambda_P$. Data from 17 simulations of the three parameter sweeps are presented: drag timescale $\tau_u$ from 0.125 to 8 d (orange triangles), thickness relaxation timescale $\tau_r$ from 2.5 to 40 d (green diamonds), convective footprint $l_c$ from 5 to 80 km (blue squares), and the reference simulation (black circle). The circulation scale is $2\pi/\langle K\rangle$, where $\langle K\rangle$ is the power-weighted mean wavenumber of the horizontal wind, computed from daily snapshots. Symbols show the mean over days 80--100 and vertical bars show the range of the daily values. The line is 1:1. Letters refer to the panels of Fig. \ref{fig:map-parameter-sweep}. The case $l_c$ = 20 km was run in both the 8000 km and the 16,000 km domains, labeled with f.}
    \label{fig:scaling}
\end{figure}

Figure~\ref{fig:model-formulation}d shows the growth rate of the slow mode from numerically solving Eq. (\ref{eq:growth-timescales}) or Eq. (S19) in Text S3. For the reference parameters (black), the growth rate has a broad peak centered around 1,000 km and clear short-wave and long-wave cutoffs, at about 100 km and 15,000 km. With $l_c=0$ (grey), the growth rate increases with wavenumber toward a constant value and the short-wave cutoff disappears. With $l_c=40$ km (blue), the short-wave cutoff moves to about 380 km, consistent with Eq.~(\ref{eq:short-K}): the convective footprint sets the short-wave cutoff. The long-wave cutoff is unchanged, so the unstable band narrows and the peak becomes sharper; that is, scale selection is more effective. With $\tau_u=0.5$ d (orange), it is the long-wave cutoff that moves, from about 15,000 km to 6,600 km, as expected from Eq.~(\ref{eq:long-K}), and the band narrows from the other side. The symbols in Fig.~\ref{fig:model-formulation}d show the growth rates diagnosed from the numerical simulations over days 6--14. They fall on the theoretical curves, which confirms that the linear analysis and the numerical model are consistent and that the early growth of aggregation in the simulations is this linear instability. The linear theory therefore predicts the range of scales that grow fastest during the linear growth stage.

\section{Circulation Scale of the Aggregated State}
Figure~\ref{fig:map-parameter-sweep} shows maps of the $u$ wind on day 100 in simulations with different parameters. As $\tau_u$ increases from 0.125 to 8 d, the spatial scale of the circulation increases (Fig.~\ref{fig:map-parameter-sweep}a--d). As $l_c$ increases from 5 to 80 km, the scale increases even more (Fig.~\ref{fig:map-parameter-sweep}e--h). Varying $\tau_r$ (not shown) has a similar but weaker effect than varying $\tau_u$. These systematic changes are qualitatively consistent with the linear theory: increasing $\tau_u$ moves the long-wave cutoff to longer wavelengths, and increasing $l_c$ moves the short-wave cutoff to longer wavelengths, so both shift the instability toward larger scales.

Figure~\ref{fig:scaling} plots the circulation scale against $\lambda_P$ for 17 simulations spanning a wide range of parameters: $\tau_u$ from 0.125 to 8 d, $\tau_r$ from 2.5 to 40 d, and $l_c$ from 5 to 80 km, each sweep covering more than an order of magnitude. For each simulation, we diagnose the circulation scale as $2\pi/\langle K\rangle$, where $\langle K\rangle$ is the power-weighted mean wavenumber of the horizontal wind, averaged over the last 20 days, and we compute $\lambda_P$ from that simulation's parameters. The data points lie close to the 1:1 line, suggesting that the linear theory also helps explain the scale of the circulation in the aggregated state. 

However, $\lambda_P$ does not explain the scale of the moist patches and bands, which are much narrower than the circulation scale. The fraction of the domain occupied by moist regions decreases from about one half during the growth phase to about one quarter by day 40 and changes little afterwards (Fig.~2), which marks the transition from linear growth to nonlinear saturation. Linear theory treats moist and dry anomalies symmetrically, so it cannot explain this asymmetry or the width of the moist bands; we leave both to future work.

\section{Conclusion and Discussion}
We have developed a moist shallow-water model that can successfully simulate convective self-aggregation from the RCE state with small amplitude random noise. This model simulates the boundary layer as a one-layer fluid with constant density, lying below a free troposphere with lower density. Precipitation depends on layer thickness and relative humidity, and each convective event has a finite footprint $l_c$. Convection aggregates spontaneously in domains of 200 km and larger, but not in a 100 km domain with the reference parameter values. The aggregated state consists of narrow moist patches and bands surrounded by broad dry regions, with circulations of order 1,000 km. 

A linear analysis about RCE explains the development and the horizontal scale of the circulation. With a negative GMS, a slowly varying mode is linearly unstable. Thus, the aggregation mechanism relies on convectively coupled circulations that import more moisture than the associated precipitation removes. Only a finite range of spatial scales is unstable. The convective footprint sets the short-wave cutoff, at about ten times $l_c$, and gravity-wave adjustment sets the long-wave cutoff. The fastest-growing wavelength $\lambda_P$ scales as the geometric mean of $l_c$ and the gravity-wave adjustment length $\tilde l_{\rm grav}$ (Equations \ref{eq:peak-K} - \ref{eq:KP_geometric_mean}). This theory does not only explain the scale selection in the linear growth stage (Fig. \ref{fig:model-formulation}d), but also the circulation scale at the statistical equilibrium (Fig. \ref{fig:scaling}). 

CRMs do not produce aggregation in small domains \cite{Bretherton2005, Muller2012}, and our simple model reproduces this behavior. Our interpretation is that aggregation requires the domain to be larger than the short-wave cutoff $\lambda_S$: in a smaller domain no unstable wave fits, and in a domain only slightly larger, such as our 100 km case, the longest wave grows too slowly to matter. This is broadly consistent with \citeA{Yang2018b}, who proposed that a CRM domain must exceed the natural length scale of aggregation in order to simulate it. This idea could be further tested in a CRM by diagnosing the growth rate of each wavenumber during the initial growth of a large-domain simulation, as in Fig.~\ref{fig:model-formulation}d, a test we leave to future work.

The proposed instability mechanism is closely related to that of moisture modes for the MJO \cite{Zhang2020, Sobel2013, Adames2016}. In both cases, the instability relies on a negative effective GMS. Beyond the absence of rotation, however, our model differs from these moisture-mode models in four important ways. First, precipitation depends on both layer thickness and humidity. Second, the finite convective footprint provides a physical short-wave cutoff; without it, the growth rate approaches a constant at short wavelengths (Fig. \ref{fig:model-formulation}d). Third, our model describes the dynamics of a reduced-gravity lower layer and retains the time derivatives of both wind and layer thickness. Fourth, the instability does not require radiative or wind-induced surface-flux feedbacks. The radiative cooling rate is prescribed and constant, and surface wind speeds remain below the prescribed wind speed floor, so surface fluxes act as a linear damping that is independent of wind speed.

Of particular interest is the difference in the mechanisms for scale selection. \citeA{Sobel2012,Sobel2013} introduce diffusion to damp short waves, whereas \citeA{Adames2016} invoke a scale-dependent radiative feedback to achieve scale selection. Because radiative heating depends on temperature, humidity, and clouds, prescribing the scale dependence of this feedback implicitly introduces a characteristic length scale into the coupled moisture–circulation system. Here, we identify an alternative, physically motivated mechanism for scale selection: the finite spatial footprint of convection itself suppresses instability at short wavelengths, and the finite gravity wave adjustment suppresses instability at long wavelengths. Thus, the instability can only occur over the intermediate wavelengths. 

Our model represents the lowest 2--3~km of the troposphere and assumes a negative gross moist stability (GMS) in the absence of explicit radiative feedbacks. This formulation is motivated in part by \citeA{Yao2023}, who showed that convective self-aggregation can occur without radiative feedbacks in warm climates when the CRM domain is sufficiently large. Rotating RCE simulations with a multiscale model further show that the MJO can emerge spontaneously without radiative feedbacks \cite{Yang2024}. The negative GMS is consistent with CRM studies showing that shallow overturning circulations transport moist static energy upgradient and thereby promote convective self-aggregation \cite{Bretherton2005}. Alternatively, the GMS in our model can be interpreted as an effective GMS, in which the efficiency parameter $\alpha$ represents the net diabatic effect per unit precipitation, including the radiative heating associated with convection.

Two extensions are natural next steps. First, our model neglects the buoyancy effect of water vapor: moist air is lighter than dry air at the same temperature and pressure \cite{Yang2022, Yang2023, Seidel2024}. In the boundary layer this lowers the pressure in the moist regions and strengthens the convergence into them, which may favor aggregation and control its scale in CRMs \cite{Yang2018a, Yang2018b}; it could be included through a pressure-gradient force that depends on the moisture gradient. Second, adding rotation would connect this framework to tropical cyclones, which can emerge spontaneously in rotating RCE simulations \cite{Bretherton2005}, even without radiative or surface-flux feedbacks \cite{RamirezReyes2021}. On an $f$-plane, the same linear analysis would show how rotation modifies the instability and its scale selection, and simulations would show whether the moist bands organize into cyclone-like vortices.

\section*{Conflict of Interest declaration}
The author declares there are no conflicts of interest for this manuscript.

\acknowledgments
This work was developed while D.Y. was teaching a graduate course on tropical atmospheric dynamics at Stanford University (GP 234). An earlier version was presented in the class, and feedback from the students improved this work. D.Y. thanks David Neelin and Zhihong Tan for helpful discussions and Hao Fu for providing useful references. This work was supported by NSF CAREER Award 2700560 and a Packard Fellowship for Science and Engineering.

%
%

\bibliography{Yang2026}

%
%
%
%
%

\end{document}